\documentclass{ieeetj}
\usepackage{cite}
\usepackage{amsmath,amssymb,amsfonts}
\usepackage{algorithmic}
\usepackage{graphicx,color}
\usepackage{textcomp}
\usepackage{xcolor}
\usepackage{booktabs}
\usepackage{multirow}
\usepackage{tikz}
\usepackage[most]{tcolorbox}

\usetikzlibrary{arrows.meta,positioning,fit,backgrounds,calc,decorations.pathmorphing}
\definecolor{foamblue}{RGB}{38,92,138}
\definecolor{foamorange}{RGB}{230,126,34}
\definecolor{foamgreen}{RGB}{47,158,102}
\definecolor{foamred}{RGB}{201,66,70}
\definecolor{foamber}{RGB}{226,135,67}
\definecolor{foamink}{RGB}{42,52,62}

\usepackage{hyperref}
\usepackage{algorithm,algorithmic}

\AtBeginDocument{\definecolor{tmlcncolor}{cmyk}{0.93,0.59,0.15,0.02}\definecolor{NavyBlue}{RGB}{0,86,125}}

\def\seclogo{}
\def\authorrefmark#1{\ensuremath{^{\textbf{#1}}}}

\usepackage{colortbl}  
\usepackage{caption}

\newcommand{\optionalSep}{%
  \mathrel{\vphantom{\mid}\smash{%
    \tikz[baseline=0.8ex]{%
      \draw[dash pattern=on 2pt off 1.5pt]
        (0,0) -- (0,2.6ex);}}}}

\begin{document}
\markboth{}{}
\title{NativeFOA: Representation, Editing, and Benchmarking for Spatial Audio}

\author{Zining Liang\authorrefmark{1,$\ast$}, Junjie Shi\authorrefmark{2,$\ast$}, Runbang Wang\authorrefmark{1}, Shlomo Dubnov\authorrefmark{3}, Xuzhou Ye\authorrefmark{2,$\dagger$}, and Qiuqiang Kong\authorrefmark{1,$\dagger$}}
\affil{Department of Electronic Engineering, The Chinese University of Hong Kong, Hong Kong SAR, China}
\affil{ByteDance}
\affil{Department of Music and CSE, University of California San Diego, USA}
\corresp{$\ast$ Equal contribution. $\dagger$ Corresponding authors: Xuzhou Ye and Qiuqiang Kong.}

\begin{abstract}
Spatial audio editing for immersive media requires jointly controlling semantic content and sound-field geometry while preserving the surrounding acoustic scene. This task introduces three critical requirements: multi-channel representations that retain spatial cues essential for source localization, editing models that modify instructed targets without altering non-target components, and evaluation protocols that go beyond overall audio quality and instruction adherence to measure target grounding, spatial accuracy, and surrounding soundscape preservation.
To address these challenges, we introduce \textbf{NativeFOA}, a unified framework operating directly in the first-order Ambisonics (FOA) domain. For representation, \textbf{NativeFOA-VAE} introduces a novel spatial reconstruction objective that improves acoustic fidelity and spatial consistency. Building on this latent representation, \textbf{NativeFOA-Editor} leverages conditional flow matching to perform source trajectory modification, source removal, and source replacement while keeping the non-target sound field intact. To evaluate spatial editing systematically, we establish \textbf{NativeFOA-Bench} to jointly assess target spatial accuracy, audio fidelity, and non-target preservation. 
Experiments demonstrate that NativeFOA achieves state-of-the-art performance across all tasks, with accurate target control and faithful non-target preservation. Demo and code are provided at: \url{https://nativefoa.github.io/}.
\end{abstract}


\maketitle

\section{Introduction}
\begin{figure*}[!h]
    \centering
    \includegraphics[width=\textwidth]{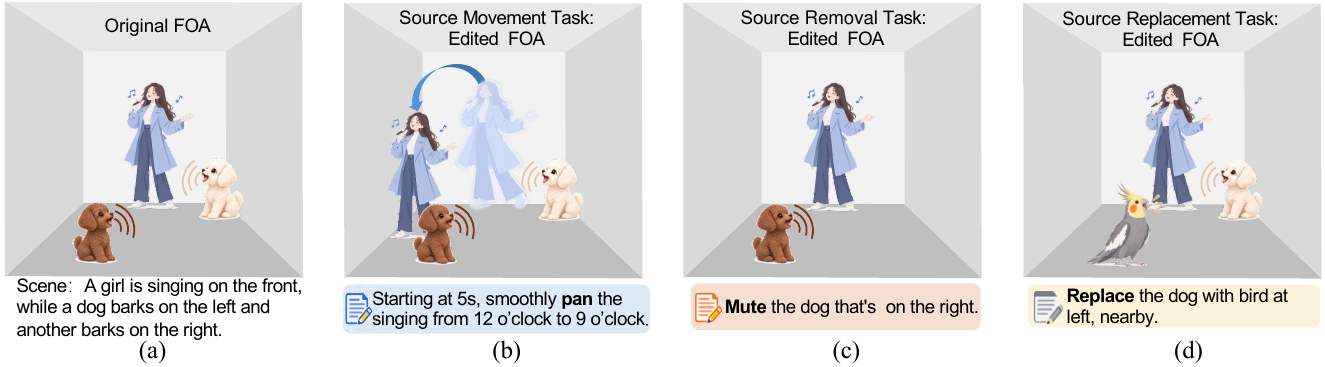} 
    \caption{Overview of the FOA editing tasks. (a) Original acoustic scene. (b) \emph{Move}: relocating the target source (singer) along a specified trajectory within a given time interval. (c) \emph{Remove}: removing the target source (right dog). (d) \emph{Replace}: replacing the target source (left dog) with a new source (bird) while retaining its spatial and acoustic characteristics. Non-target sound sources are preserved across all tasks.}
    \label{fig:overview}
\end{figure*}

Immersive audio editing requires joint manipulation of semantic acoustic content and spatial sound field geometry. Within a complex acoustic scene formed by multiple distributed sources, practical editing demands modifying a designated sound while keeping the surrounding soundscape intact. Common operations include translating a source along a prescribed spatial trajectory, eliminating an interfering acoustic source, or altering source content while preserving its spatial directivity and room acoustics. Consequently, spatial audio editing introduces challenges compared to conventional content editing.

Existing audio editing research has primarily focused on monaural and stereo formats, exploring content generation, modification, and semantic consistency \cite{zhu2026audio,lan2026smartdj,liu2025thinksound}. Editing spatially structured acoustic scenes, however, requires modeling relationships among sound sources while preserving the properties of the scene. This paper focuses on First-Order Ambisonics (FOA), a scene-based spatial audio format that represents three-dimensional sound fields through one omnidirectional component W and three orthogonal directional components Y, Z and X. Editing FOA audio introduces challenges in representation learning, generative modeling, and evaluation. First, effective latent representations need to retain cross-channel spatial cues essential for source localization and sound field rendering. Second, editing models are expected to identify and modify the target source according to user instructions while preserving non-target acoustic components. Third, the evaluation should extend beyond overall audio quality and instruction adherence to assess target-source grounding, the spatial accuracy of the edited source, and the preservation of the surrounding soundscape.

To address these challenges, we formulate three representative FOA editing tasks that jointly model source identity and sound field structure, as illustrated in Fig.~\ref{fig:overview}. Specifically, \emph{Move} relocates a target source along a specified trajectory within a designated time interval; \emph{Remove} selectively removes the target source from the soundscape; and \emph{Replace} substitutes a target source with a new sound while retaining its original spatial position, distance, and room acoustics.

Building on this formulation, we introduce \textbf{NativeFOA}, a unified framework for representation learning, instruction-guided editing, and evaluation in the native FOA domain. The framework comprises:
\begin{itemize}
    \item \textbf{VAE}: A high-fidelity FOA representation model that preserves acoustic content and spatial cues through a novel sum-and-diff spectral objective.
    \item \textbf{Editor}: A conditional flow-matching approach to spatially controlled FOA editing, supporting \emph{Move}, \emph{Removal}, and \emph{Replace} tasks in the latent space.
    \item \textbf{Benchmark}: A comprehensive benchmark comprising multi-task test sets to assess editing effectiveness, spatial accuracy, and background preservation.
\end{itemize}
Extensive experiments on NativeFOA-Bench demonstrate state-of-the-art spatial accuracy of our approach across all three editing tasks.

\begin{figure*}[!h]
    \centering
    \includegraphics[width=\textwidth]{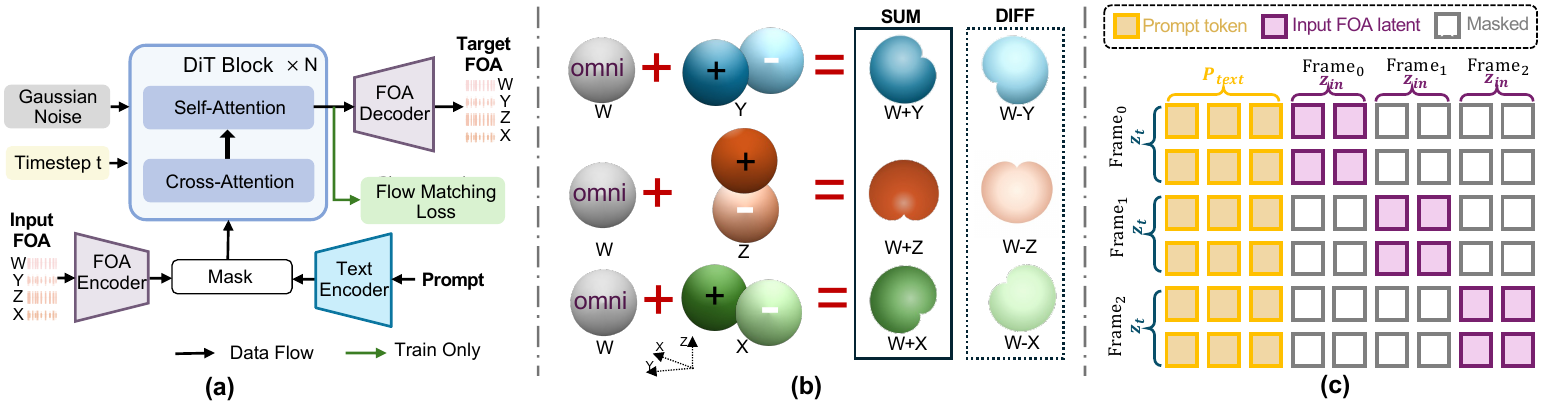} 
    \caption{NativeFOA architecture for spatially consistent FOA reconstruction and instruction-guided latent editing.
(a) A text-conditioned Transformer performs latent-space editing through conditional flow matching.
(b) Sum-and-Diff spectral objective for FOA VAE reconstruction.
(c) Cross-attention mask for text and input FOA conditioning. Each target latent frame can attend to all prompt tokens, with input FOA tokens visible only at the corresponding time frame.}
    \label{fig:backbone}
\end{figure*}

\section{Related Work}

\subsection{Neural Audio Representations}
Neural audio representations provide compact latent spaces for audio generation and editing. Stable Audio Open uses a continuous VAE for high-fidelity stereo reconstruction~\cite{stableaudioopen}.
OmniAudio extends this architecture to FOA using equally weighted channel-wise spectral losses~\cite{omniaudio}, which do not explicitly supervise cross-channel spatial relationships.
FOA Tokenizer addresses spatial preservation in low-bitrate discrete representations through an intensity-vector consistency loss~\cite{spatialconsistency}.
For continuous FOA representation learning, we propose a Sum-and-Diff spectral objective that constrains cross-channel relationships. 
We also adopt a scalable data strategy that supplements scarce real FOA recordings.

\subsection{Instruction-Guided Audio Editing}
Instruction-guided audio editing modifies specified content in an original recording according to natural-language instructions. Audio ControlNet augments pre-trained audio generators with control networks for loudness, pitch, and event timing, and further supports temporally localized event insertion and removal~\cite{zhu2026audio}. SmartDJ addresses instruction-guided stereo editing by using an audio language model to analyze the input scene and plan atomic operations, which a latent diffusion editor executes sequentially. Its operations include source addition, removal, extraction, loudness adjustment, and direction modification~\cite{lan2026smartdj}. ThinkSound combines multimodal chain-of-thought reasoning with an audio generation model, enabling object-focused refinement through visual selection and instruction-guided addition, removal, inpainting, and extension~\cite{liu2025thinksound}. While prior work primarily focuses on mono or stereo audio, our framework enables fine-grained control over 3D trajectories and acoustic properties directly within native FOA sound fields. This ensures spatially coherent editing essential for immersive media, keeping modified sources physically consistent with their acoustic environments.

\subsection{Spatial Audio Generation}
FOA generation methods use semantic and spatial conditions to control synthesized sources. ImmerseDiffusion and Diff-SAGe generate FOA conditioned on text with spatial and acoustic parameters~\cite{heydari2024immersediffusion,kushwaha2024diff}. SonicMotion further investigates moving source generation, using either spatial text descriptions or explicit trajectory conditions to control source motion~\cite{moving3d}. 
Visual scenes provide another source of spatial conditioning: OmniAudio generates FOA from 360-degree video~\cite{omniaudio}, while DynFOA incorporates dynamic scene reconstruction to account for source motion and environmental acoustic interactions~\cite{luo2026dynfoa}. 
While the concurrent work SwanWeave~\cite{SwanWeave} explores multi-task instruction-guided FOA editing, NativeFOA presents a more comprehensive native-FOA framework that unifies representation learning, spatial editing, and evaluation, with an emphasis on sound-field fidelity and spatial editing precision.

\section{Proposed Method}
\label{sec:framework}
Our approach learns audio representations and performs spatial editing directly in the native FOA domain. This section first defines the Move, Remove, and Replace tasks, then introduces a high-fidelity FOA representation that preserves acoustic content and cross-channel spatial relationships, and finally describes conditional flow-matching editing in the latent space.

\subsection{FOA Editing Formulation}
\label{sec:tasks}
Given an input FOA $\mathbf{a}_{\mathrm{in}}\in\mathbb{R}^{C\times L}$ and an editing instruction $p$ in text format, the objective is to produce an edited FOA $\mathbf{a}_{\mathrm{gen}}\in\mathbb{R}^{C\times L}$ that satisfies the instruction. Here, $C=4$ denotes the FOA channels in $[W,Y,Z,X]$
order, and $L$ is the number of audio samples. The editing process is formulated as follows.
\begin{equation}
\mathbf{a}_{\mathrm{gen}}=
\mathcal{G}_{\Theta}
\left(\mathbf{a}_{\mathrm{in}},p;\,\mathbf{r}_{\mathrm{src}}\right),
\end{equation}
where mono reference audio  $\mathbf{r}_{\mathrm{src}}\in\mathbb{R}^{L}$ is only provided as the replacement content for the Replace task.

As illustrated in Fig.~\ref{fig:overview}, \emph{Move} manipulates the spatial trajectory of the target source along the specified path, optionally constrained to a defined time interval. \emph{Remove} selectively eliminates the target sound event while keeping the background soundscape intact. \emph{Replace} substitutes the target source with a reference sound $\mathbf{r}_{\mathrm{src}}$, strictly preserving its original spatial position and room acoustic response.

\subsection{Native FOA Latent Representation}
\label{sec:vae}

NativeFOA-VAE follows the convolutional VAE architecture
of Stable Audio Open~\cite{stableaudioopen}, using strided
convolutions for encoding and transposed convolutions
for decoding.
The encoder maps an FOA waveform $\mathbf{a}\in\mathbb{R}^{C\times L}$ to a continuous
latent sequence $\mathbf{z}\in\mathbb{R}^{L_z\times D}$,
while the decoder maps the latent sequence
back to the waveform.
Here, $L_z$ and $D$ are the latent sequence length and feature dimension, respectively.

FOA spatial cues depend on inter-channel amplitude and phase relationships. Existing FOA reconstruction objectives apply spectral losses to individual channels~\cite{omniaudio}, without explicitly comparing these relationships.
We therefore propose a \textbf{Sum-and-Diff (SD) spectral
loss} that supervises paired directional responses. As illustrated in Fig.~\ref{fig:backbone}(b), we combine
the omnidirectional component $W$ with the first-order directional components $Y$, $Z$, and $X$ to form three pairs of oppositely oriented beam responses:
\begin{equation}
\label{eq:b_sd}
\begin{aligned}
\mathbf{B}^{+}&=[W+Y,W+Z,W+X],\\
\mathbf{B}^{-}&=[W-Y,W-Z,W-X].
\end{aligned}
\end{equation}
With $\mathcal{M}$ denoting the multi-resolution STFT loss, the SD loss is defined as
\begin{equation}
\label{eq:sd}
\mathcal{L}_{\mathrm{SD}}=\tfrac{1}{2}\left[
\mathcal{M}(\hat{\mathbf{B}}^{+},\mathbf{B}^{+})+
\mathcal{M}(\hat{\mathbf{B}}^{-},\mathbf{B}^{-})\right].
\end{equation}
To jointly preserve audio fidelity and spatial consistency, we train the VAE with the proposed SD loss together with standard reconstruction, adversarial, feature-matching, and KL regularization losses:
\begin{equation}
\begin{aligned}
\mathcal{L}_{\mathrm{VAE}}={}&
\lambda_{\mathrm{rec}}\mathcal{L}_{\mathrm{MRSTFT}}+
\lambda_{\mathrm{adv}}\mathcal{L}_{\mathrm{adv}}+
\lambda_{\mathrm{feat}}\mathcal{L}_{\mathrm{feat}}\\
&+\lambda_{\mathrm{KL}}\mathcal{L}_{\mathrm{KL}}
+\lambda_{\mathrm{SD}}\mathcal{L}_{\mathrm{SD}}.
\end{aligned}
\end{equation}

Given the scarcity of real FOA recordings, we combine available Sphere360~\cite{omniaudio} with reverberant multi-source scenes rendered using Ambisonic room impulse responses (RIRs) and FOA signals constructed on the fly from public audio datasets.
For on-the-fly data generation pipeline, source directions are sampled uniformly on the unit sphere, and the multi-channel FOA waveforms are synthesized via spherical harmonic projection of the monaural audio.
This lightweight construction enables directions and source combinations to be resampled during training, while RIR-rendered scenes provide reverberant acoustic conditions. Dataset sizes and sampling proportions are provided in the experimental setup.

\subsection{Conditional Flow-Matching Editor}
\label{sec:editor}

As illustrated in Fig.~\ref{fig:backbone}(a),
NativeFOA-Editor performs text-guided editing in the
latent space of the NativeFOA-VAE. The encoder
maps the input and target FOA signals to
\begin{equation}
\mathbf{z}_{\mathrm{in}}=E(\mathbf{a}_{\mathrm{in}}),
\qquad
\mathbf{z}_{\mathrm{tgt}}=E(\mathbf{a}_{\mathrm{tgt}}),
\end{equation}
where
$\mathbf{z}_{\mathrm{in}},\mathbf{z}_{\mathrm{tgt}}
\in\mathbb{R}^{L_z\times D}$.
The editor learns to generate $\mathbf{z}_{\mathrm{tgt}}$
conditioned on the input scene and editing instruction.

We formulate target latent generation through conditional
flow matching. Given Gaussian noise
$\mathbf{z}_0\sim\mathcal{N}(\mathbf{0},\mathbf{I})$
and $t\sim\mathcal{U}(0,1)$, the interpolation path is defined as
\begin{equation}
\mathbf{z}_t=(1-t)\mathbf{z}_0
+t\mathbf{z}_{\mathrm{tgt}},
\end{equation}
whose target velocity is
\begin{equation}
u(\mathbf{z}_t\mid\mathbf{z}_0,\mathbf{z}_{\mathrm{tgt}})
=\mathbf{z}_{\mathrm{tgt}}-\mathbf{z}_0.
\end{equation}
A diffusion Transformer (DiT) parameterizes the
conditional velocity field
$v_\phi(\mathbf{z}_t,t;\mathcal{C})$,
where $\mathcal{C}$ contains the text and audio conditions.

To construct $\mathcal{C}$, we encode the instruction
$p$ into text tokens $P_{\mathrm{text}}$ using T5~\cite{ni2022sentence}.
For Replace, the mono replacement
audio $\mathbf{r}_{\mathrm{src}}$ is additionally encoded by placing it in the
$W$ channel and zero-padding the directional channels
$
\mathbf{z}_{\mathrm{src}}
=E([\mathbf{r}_{\mathrm{src}};\mathbf{0};\mathbf{0};\mathbf{0}])
\in\mathbb{R}^{L_z\times D}.
$
Together with the input FOA latents, these tokens form
the conditioning sequence
\begin{equation}
\mathcal{C}=
\left[
P_{\mathrm{text}}
\,\middle|\,
\mathbf{z}_{\mathrm{in}}
\,\optionalSep\,
\mathbf{z}_{\mathrm{src}}
\right],
\end{equation}
where the dashed separator indicates that
$\mathbf{z}_{\mathrm{src}}$ is included only for Replace.

The conditioning sequence $\mathcal{C}$ is incorporated
into the DiT through masked cross-attention.
As illustrated in Fig.~\ref{fig:backbone}(c), each frame
of $\mathbf{z}_t$ can attend to all text tokens but only
the input FOA tokens in the corresponding time frame.
The replacement-source latent $\mathbf{z}_{\mathrm{src}}$ follows the same temporal masking rule.
This provides global editing instructions together with
temporally aligned audio context for modifying the target
while preserving non-target sources.

The editor is trained to predict the target velocity
using the flow-matching objective
\begin{equation}
\label{eq:fm}
\mathcal{L}_{\mathrm{FM}}
=
\mathbb{E}_{(\mathbf{z}_{\mathrm{tgt}},\mathcal{C}),
             \mathbf{z}_0,t}
\left[
\left\|
v_\phi(\mathbf{z}_t,t;\mathcal{C})
-
u(\mathbf{z}_t\mid\mathbf{z}_0,\mathbf{z}_{\mathrm{tgt}})
\right\|_2^2
\right].
\end{equation}

During inference, we initialize the target latent with
Gaussian noise and integrate the predicted velocity
field using a 50-step Euler solver:
\begin{equation}
\label{eq:euler}
\mathbf{z}_{t+\Delta t}
=
\mathbf{z}_t+
v_\phi(\mathbf{z}_t,t;\mathcal{C})\Delta t,
\end{equation}
where $\Delta t=1/50$.
Finally, the frozen VAE decoder maps the final latent
$\mathbf{z}_{gen}$ to the edited FOA waveform.


\section{Data Construction and NativeFOA-Bench}
\subsection{Data Construction}
\label{sec:data}
\textbf{Source corpus composition and filtering.} \enspace
Source material is collected from publicly available audio datasets
covering large-scale labeled sound events, speech, professionally produced music with isolated source stems, and multitrack music recordings with instrument tracks. We categorize the sources into two distinct pools: a foreground pool of \emph{point-source-like} sounds (e.g., discrete sound events, speech, and isolated instruments) and a background pool of \emph{diffuse} environmental ambience. Foreground signals are rendered as directional sources, whereas background signals are modeled as diffuse sound fields.
We use an LLM-assisted classifier to divide the source labels into these two pools, followed by filtering to remove silent and overly short clips.

\textbf{Spatial scene and paired data construction.} \enspace
Each scene contains up to three sources in total. 
We render the foreground sources with Ambisonic room impulse responses~\cite{hu2024selective} drawn from approximately $2{,}000$ room geometries, producing 44.1 kHz FOA scenes in WYZX channel order. 
Each sample pairs an input FOA scene with a text instruction $p$ and its edited target, taking the form $(\mathbf{a}_{\mathrm{in}},p,\mathbf{a}_{\mathrm{tgt}})$for Move and Remove; Replace additionally includes monaural source audio
$\mathbf{r}_{\mathrm{src}}$. 
We construct approximately \(500\) hours of paired data for each task.
All audio is loudness-normalized, and latent representations are precomputed with the frozen NativeFOA-VAE encoder for editor optimization.

\begin{figure}[!h]
    \centering
    \includegraphics[width=0.48\textwidth]{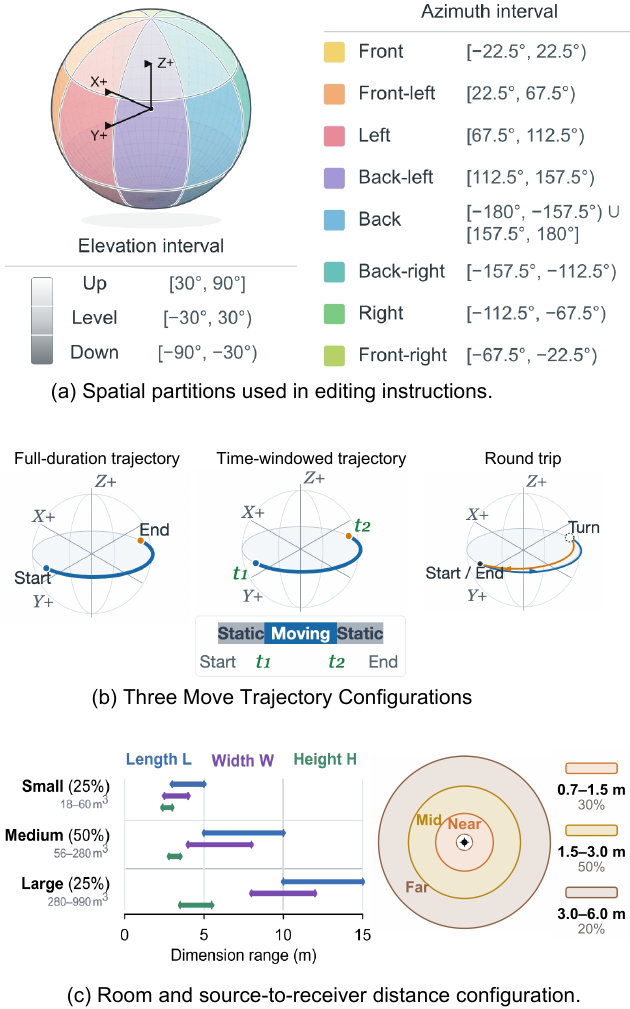} 
    \caption{Detail of prompt design and benchmark (a) Spatial partitions used in editing instructions. (b) Examples of three trajectory paradigms in NativeFOA-Bench, and (c) Room and source-to-receiver distance configuration in NativeFOA-Bench.}
    \label{fig:bench}
    \vspace{-0.5cm}
\end{figure}

\textbf{Instruction generation.} \enspace
Each instruction specifies a target source and the desired editing operation, optionally augmented with spatial and temporal constraints. Spatial directions in the instructions are expressed using either the labels in Fig.~\ref{fig:bench}(a) or clock-face positions. To enhance linguistic diversity, we prompt Qwen3-8B to paraphrase the initial templates into varied syntactic structures, followed by a quality verification step using GPT-5.4.


\subsection{NativeFOA-Bench}
\label{sec:bench}

NativeFOA-Bench comprises $300$ evaluation cases, evenly distributed across the Move, Remove, and Replace tasks. Each case contains a $10$\,s, $44.1$\,kHz FOA scene in $WYZX$ format.
Target classes are distributed at a $5{:}3{:}2$ ratio across sound events, speech, and music. 

For the \textbf{Movement} task, we evaluate trajectory accuracy, temporal control, and interfering source preservation. Guided by a natural-language prompt specifying a coarse trajectory, the target source moves along a designated angular path while the interfering source remains stationary. 
Test cases comprise three trajectory types in a $40{:}40{:}20$ ratio, balanced across clockwise and counterclockwise directions: 
(1)~\emph{Full-duration trajectories} evaluate continuous tracking across the entire clip; 
(2)~\emph{Time-windowed trajectories} examine whether motion is strictly confined to the specified temporal interval while remaining stationary before and after; and 
(3)~\emph{Round trips} assess the model's ability to handle trajectory reversal and return to the origin. 
Examples of these three trajectory paradigms are illustrated in Fig.~\ref{fig:bench}(b).

The \textbf{Removal} task evaluates the model's ability to selectively eliminate a target source while preserving the interfering source. We divide the evaluation into two distinct setups based on how the target is disambiguated:
(1)~\emph{Semantic-Referent Removal:} The target and interfering sources belong to different acoustic categories (e.g., dog barking vs. footsteps, or vocals vs. guitar), allowing the instruction to specify the target solely by its category label without any spatial or directional descriptors.
(2)~\emph{Spatial-Referent Removal (Same-Class Challenge):} Both sources share the same semantic category (e.g., two cat vocalizations or two male speakers). In this case, class labels alone are insufficient, requiring explicit spatial cues (e.g., coarse arrival directions) in the prompt to disambiguate the target. This setup strictly tests whether the model leverages FOA spatial representations rather than relying on semantic shortcuts.
Across both setups, the angular separation between the two sources ranges from $30^\circ$ to $175^\circ$. Furthermore, static and moving targets are equally balanced, with moving trajectories configured identically to those in the Movement task.

For the \textbf{Replacement} task, we evaluate the inheritance of the original target's spatial and acoustic attributes by the replacement content.
Each case provides mono source audio $\mathbf{r}_{\mathrm{src}}$. The instruction describes the target and replacement content, with an optional direction description. The model must place the replacement at the original target's angle and match its
room response while preserving the interferer. Scenes are rendered using Ambisonic room impulse responses~\cite{hu2024selective}. Shoebox geometries are sampled from three size tiers following acoustic parameters in ISO~3382-2~\cite{iso3382_2}, and stratified into near, mid, and far source-distance tiers at proportions of $30\%$, $50\%$, and $20\%$, respectively. Rendering requires a minimum inter-source distance of $0.5$\,m, a wall clearance of $0.3$\,m, and a source--receiver distance of $0.7$\,m. Figure~\ref{fig:bench}(c) summarizes the benchmark configurations.

Finally, to ensure data quality, benchmark source recordings are disjoint from the training corpus, with room configurations and rendering seeds sampled independently. Quality assurance combines automated validation with manual inspection. Automated checks verify duration, sampling rate, channel order, source activity, clipping, and consistency across scene metadata, editing instructions, and reference edits. The retained cases are then manually reviewed to exclude unreliable labels, localization errors, poorly distinguishable target-interferer pairs, and perceptible rendering artifacts. To ensure compatibility with the SELD-based evaluator, each evaluation scene contains exactly two directional sources.

\definecolor{rowgray}{gray}{0.93}
\begin{table*}[t]
\centering
\caption{Reconstruction performance of NativeFOA-VAE and baseline VAEs on Sphere360 testset.
ICPC/CCPC: inter-/cross-channel phase coherence~\cite{earvae};
MAE/EW-MAE: mean and reference-energy-weighted mean angular error
between reference and reconstructed DOAs estimated from intensity vectors.}
\label{tab:codec}
\setlength{\tabcolsep}{5pt}
\renewcommand{\arraystretch}{1.15}
\begin{tabular}{lccccccc}
\toprule
Model
  & MR-STFT$\downarrow$
  & Mel dist$\downarrow$ 
  & ICPC$\uparrow$ & CCPC$\uparrow$
  & MAE($^{\circ}$)$\downarrow$ & EW-MAE($^{\circ}$)$\downarrow$ \\
\midrule
OmniAudio VAE~\cite{omniaudio}
  & 0.138 & 0.0075 & 0.734 & 0.776  & 54.7 & 54.9 \\
SAO VAE~\cite{evans2025stable}
  & 0.117 & 0.0059 & 0.806 & 0.825  & 23.5 & 22.6 \\
\midrule
\rowcolor{rowgray}
\textbf{NativeFOA-VAE (ours)}
  & \textbf{0.110} & \textbf{0.0056} & \textbf{0.806} & \textbf{0.834} & \textbf{21.6} & \textbf{20.4} \\
\rowcolor{rowgray}
\quad w/o $\mathcal{L}_{\mathrm{SD}}$
  & 0.115 & 0.0059 & 0.788 & 0.813  & 30.5 & 29.4 \\
\bottomrule
\end{tabular}
\end{table*}

\subsection{Evaluation Metrics}
\label{sec:metrics}
We evaluate the editing results from three complementary perspectives:
spatial accuracy, audio fidelity, and task-specific editing performance.

\textbf{Spatial accuracy.}\enspace\enspace
We use intensity-vector angular error (IV) and windowed
SELD localization error (DOA$^\ast$) as complementary metrics.
IV compares the active intensity vectors of the edited and
reference FOA scenes, measuring agreement in the scene-level
spatial energy structure. DOA$^\ast$ uses
OpenVocabularySELD~\cite{openvocabseld} to estimate source
directions and evaluate source-level localization after association.
For Move, DOA$^\ast$ evaluates the edited target trajectory;
for Replace, it evaluates the replacement source position;
for Remove, it evaluates the retained source position.

\textbf{Audio fidelity.}\enspace\enspace
Log-spectral distance (LSD)~\cite{liu2022neural} measures the spectral
difference between each edited output and its reference scene.
Fr\'echet Audio Distance (FAD)~\cite{fad} evaluates the distributional
distance between the generated and reference audio sets. Together,
LSD and FAD characterize sample-level spectral fidelity and
distribution-level audio quality, respectively.

\textbf{Task-specific editing performance.}\enspace\enspace
For remove, we introduce the Directional Suppression
Error (DSE). Unlike sources-to-silence measures of spatial
selectivity~\cite{lluis2023direction}, DSE compares directional
energy with the reference edit to quantify the deviation from
the intended suppression level.

Let $\mathcal{B}_{\theta[n],\phi[n]}$ denote a first-order beamformer steered toward the input target's direction, specified by azimuth $\theta[n]$ and elevation $\phi[n]$ at sample $n$.
The directional energy is
\[
E_x =
\frac{1}{|\mathcal{T}|}
\sum_{n\in\mathcal{T}}
\left|
\mathcal{B}_{\theta[n],\phi[n]}
\bigl(\mathbf{a}_x[n]\bigr)
\right|^2,
\mathbf{a}_x \in
\left\{
\mathbf{a}_{\mathrm{gen}},
\mathbf{a}_{\mathrm{gt}}
\right\}.
\]
where $\mathbf{a}_{\mathrm{gen}}$ and $\mathbf{a}_{\mathrm{gt}}$
are the generated and reference FOA signals, respectively,
and $\mathcal{T}$ denotes the evaluation interval.
We define Directional Suppression
Ratio (DSE) as
\[
\mathrm{DSE}
=
\left|
10\log_{10}
\frac{E_{\mathrm{gt}}+\epsilon}
     {E_{\mathrm{gen}}+\epsilon}
\right|,
\]
where $\epsilon>0$ ensures numerical stability.
Lower values indicate closer agreement with the reference
directional energy.

For Replace, we report F-GRAM~\cite{spatialmetrics},
the Fr\'echet distance between GRAM-based FOA representations,
to assess consistency in spectral characteristics and spatial
cues between the generated and reference scenes.

\section{Experiment Setup}
\label{sec:setup}
\subsection{Implementation Details}
\label{sec:Implementation Details}
NativeFOA-VAE adopts the Oobleck continuous autoencoder architecture
of Stable Audio Open~\cite{stableaudioopen}.
It encodes four-channel FOA audio at $44.1$\,kHz into
$64$-dimensional latent sequences at approximately $21.53$ frames
per second. Training runs for $1$M steps on approximately
$1{,}200$ hours of audio, with sampling proportions of $40\%$
real FOA recordings, $20\%$ RIR-convolved scenes, and $40\%$
on-the-fly FOA encoding. 

The NativeFOA-Editor uses a $12$-layer Transformer~\cite{dit} with a hidden
dimension of $768$, $24$ attention heads, and rotary position
embeddings. NativeFOA-VAE remains frozen during editor training. At inference, we use a $50$-step Euler ODE solver to obtain the edited latent, which is decoded into FOA audio by NativeFOA-VAE. EMA weights are used for both
NativeFOA-VAE and the editor.

\subsection{Baselines}
We compare our model against a direct editing baseline, SwanWeave~\cite{SwanWeave}, and two two-stage baselines that first separate the target source in FOA via text-conditioned extraction using MARS-Sep~\cite{zhang2025marssepmultimodalalignedreinforcedsound} and OmniSep~\cite{cheng2025omnisep}, then perform the edit on the separated components. For Remove, the separated target is subtracted from the input scene. For Move, the instruction is parsed into a trajectory, along which the separated target is re-encoded into FOA and mixed with the residual scene. For Replace, the target is first removed from the scene; an external SELD model then estimates its original trajectory, which is used to render the provided replacement audio into FOA before mixing with the residual.

\begin{figure*}[!h]
    \centering
    \includegraphics[width=\textwidth]{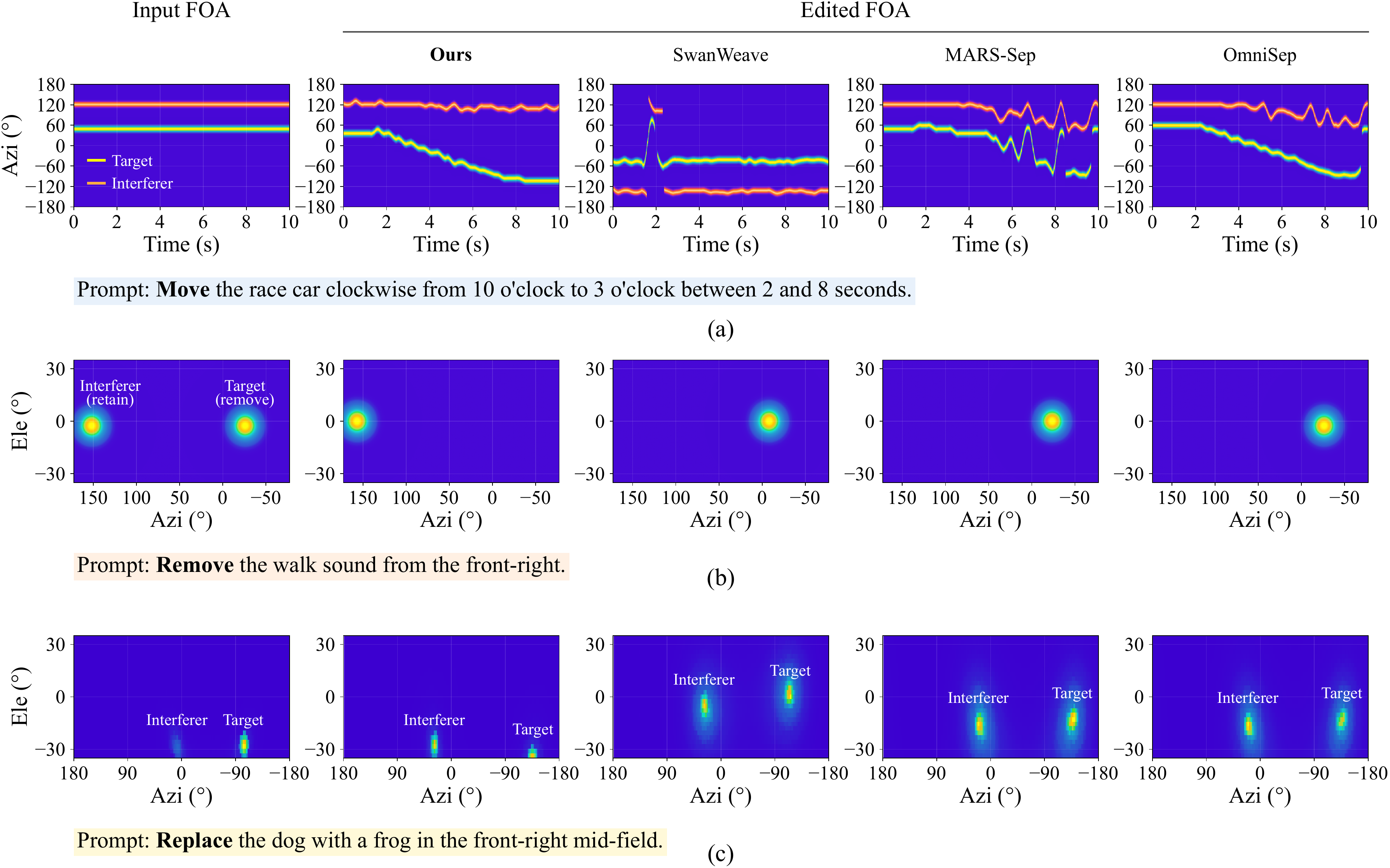} 
    \caption{Qualitative results on three FOA editing tasks: (a) Target source movement, (b) Target source removal, and (c) Target source replacement. Columns show the input and edited outputs from Ours, SwanWeave, MARS-Sep, and OmniSep.}
    \label{fig:cases}
\end{figure*}

\begin{table}[t]
\centering
\caption{Source Movement results on NativeFOA-Bench. IV and DOA$^\ast$ assess trajectory accuracy; LSD measures spectral fidelity; FAD evaluates audio quality. Lower is better for all metrics.}
\label{tab:move}
\begin{tabular}{lcccc}
\toprule
Method  & IV($^\circ$)$\downarrow$ & DOA$^{\ast}$($^\circ$)$\downarrow$ & FAD$\downarrow$ & LSD$\downarrow$\\
\midrule
SwanWeave~\cite{SwanWeave}  & 65.49 & 81.68 & 0.32 & 1.36\\
MARS-Sep~\cite{zhang2025marssepmultimodalalignedreinforcedsound} 
 & 40.69 & 48.59 & 0.06 & 0.40\\
OmniSep~\cite{cheng2025omnisep} 
& 27.10 & 44.69 & \textbf{0.05} & \textbf{0.38} \\
\textbf{Ours}   & \textbf{6.84} & \textbf{30.83} &0.14 & 1.01\\
\bottomrule
\end{tabular}\end{table}

\section{Main Results}
We first evaluate the reconstruction fidelity of NativeFOA-VAE, then assess our model and baselines on the Move, Remove, and Replace tasks, focusing on trajectory control accuracy, conditioned target removal, acoustic attribute inheritance for replacement content, and preservation of the background scene. 

\subsection{VAE Fidelity}
\label{sec:VAE Fidelity}
We evaluate NativeFOA-VAE on the Sphere360 FOA testset~\cite{omniaudio}, with all metrics computed between the decoded reconstruction and the raw FOA waveform. MR-STFT and Mel dist measure spectral reconstruction; ICPC and CCPC measure inter-channel and cross-channel phase coherence~\cite{earvae} computed on the opposing beam-response pairs in Eq.~\ref{eq:b_sd};
To assess directional fidelity, we report mean angular error (MAE)
and its energy-weighted variant (EW-MAE).
EW-MAE is defined as $$\mathrm{EW\text{-}MAE} =
\frac{\sum_s E_s e_s}{\sum_s E_s},$$
where $e_s$ is the angle between the reference and reconstructed
DOA vectors estimated from active intensity vectors for segment $s$,
and $E_s$ is the mean energy of the reference $W$ channel within
the evaluation frequency band for that segment.
We compare against two baselines: OmniAudio FOA VAE~\cite{omniaudio}
and SAO Stereo VAE~\cite{evans2025stable}. The latter encodes the
$WY$ and $ZX$ channel pairs as two stereo streams and concatenates
their latent representations.

As shown in Table~\ref{tab:codec}, NativeFOA-VAE outperforms all baselines on every metric. The variant without $\mathcal{L}_{\mathrm{SD}}$ already surpasses OmniAudio VAE on all metrics using the scalable data strategy alone, indicating that the data improvement itself yields substantial gains; adding $\mathcal{L}_{\mathrm{SD}}$ then brings consistent further improvement across all metrics, most notably on the directional metrics, where the angular error drops sharply.
$\mathcal{L}_{\mathrm{SD}}$ projects FOA onto opposite beams along the three Cartesian axes, exposing the inter-channel amplitude and phase relations as spectral differences and thereby improving the directional accuracy. The resulting VAE thus provides a spatially faithful representation for downstream editing.

\begin{table*}[t]
\centering

\caption{
Source removal results on NativeFOA-Bench.
DSE assesses target removal; LSD, IV, and DOA$^\ast$ assess the
fidelity and spatial accuracy of the remaining scene; FAD measures
audio quality. Lower is better for all metrics.
}
\label{tab:removal}

\begin{minipage}[t]{0.55\textwidth}
\vspace{0pt}
\centering
\small

\setlength{\tabcolsep}{1.8pt}
\renewcommand{\arraystretch}{1.12}

\begin{tabular*}{\linewidth}
{@{\extracolsep{\fill}}llccccc@{}}
\toprule
Scene
& Method
& DSE$\downarrow$
& LSD$\downarrow$
& IV($^\circ$)$\downarrow$ & DOA$^{\ast}$($^\circ$)$\downarrow$
& FAD$\downarrow$
\\
\midrule

\multirow{4}{*}{Overall}
& SwanWeave~\cite{SwanWeave}
& 1.56 & 3.84 & 48.75 & 63.21 & 0.24
\\

& MARS-Sep~\cite{
zhang2025marssepmultimodalalignedreinforcedsound}
& 13.37 & 3.17 & 26.91 & 46.88 & 0.27
\\

& OmniSep~\cite{cheng2025omnisep}
& 6.79 & 3.43 & 21.65 & 40.81 & 0.31
\\

& Ours
& \textbf{0.23}
& \textbf{1.80}
& \textbf{3.71}
& \textbf{3.12}
& \textbf{0.21}
\\

\midrule

\multirow{4}{*}{\shortstack[l]{Challenge\\task}}
& SwanWeave~\cite{SwanWeave}
& 3.95 & 3.86 & 53.01 & 67.75 & --
\\

& MARS-Sep~\cite{
zhang2025marssepmultimodalalignedreinforcedsound}
& 15.47 & 3.62 & 27.96 & 53.19 & --
\\

& OmniSep~\cite{cheng2025omnisep}
& 8.85 & 3.79 & 27.87 & 54.28 & --
\\

& Ours
& \textbf{0.35}
& \textbf{1.84}
& \textbf{5.64}
& \textbf{4.00}
& --
\\

\bottomrule
\end{tabular*}
\end{minipage}
\hfill
%
\begin{minipage}[t]{0.43\textwidth}
\vspace{0pt}
\centering

\newlength{\nativefoaplotheight}

\sbox0{%
  \includegraphics[
    width=0.68\linewidth
  ]{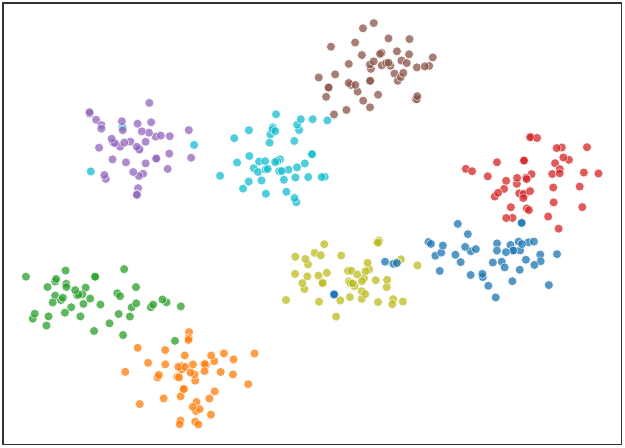}%
}

\setlength{\nativefoaplotheight}{%
  \dimexpr\ht0+\dp0\relax
}

\begin{minipage}[c]{0.68\linewidth}
\centering
\usebox0
\end{minipage}
\hfill
%
\begin{minipage}[c]{0.30\linewidth}
\centering
\small

\setlength{\fboxsep}{2.5pt}
\setlength{\fboxrule}{0.25pt}

\fcolorbox{black!25}{white}{%
  \parbox
    [c]
    [%
      \dimexpr
      \nativefoaplotheight
      - 2\fboxsep
      - 2\fboxrule
      \relax
    ]
    [c]
    {%
      \dimexpr
      \linewidth
      - 2\fboxsep
      - 2\fboxrule
      - 2.5pt
      \relax
    }
    {%
      \centering
      \begin{tabular}{@{}cl@{}}
      \multicolumn{2}{c}{Prompt}
      \\[-1pt]

      \textcolor[HTML]{2CA02C}{$\bullet$}
      & front
      \\

      \textcolor[HTML]{BCBD22}{$\bullet$}
      & front-left
      \\

      \textcolor[HTML]{1F77B4}{$\bullet$}
      & left
      \\

      \textcolor[HTML]{17BECF}{$\bullet$}
      & back-left
      \\

      \textcolor[HTML]{9467BD}{$\bullet$}
      & back
      \\

      \textcolor[HTML]{8C564B}{$\bullet$}
      & back-right
      \\

      \textcolor[HTML]{D62728}{$\bullet$}
      & right
      \\

      \textcolor[HTML]{FF7F0E}{$\bullet$}
      & front-right
      \end{tabular}
    }%
}

\end{minipage}

\refstepcounter{figure}
\label{fig:vae_alignment}

\addcontentsline{lof}{figure}{%
  \protect\numberline{\thefigure}%
  Alignment of NativeFOA-VAE Latents with Prompt Direction Categories
}

\par\vspace{10pt}

{\fontsize{10pt}{12pt}\selectfont
\textbf{Fig.~\thefigure.}
Alignment of NativeFOA-VAE Latents\\
with Prompt Direction Categories\par}

\end{minipage}

\end{table*}

\subsection{Source Movement Task}
\label{sec:res_move}
As shown in Table~\ref{tab:move}, our method consistently achieves the lowest IV and DOA$^{\ast}$ errors on the Movement Benchmark. 
Figure \ref{fig:cases}(a) substantiates this superior spatial controllability: the target source traverses smoothly along the instructed trajectory strictly within the specified temporal window, while remaining stable outside it; concurrently, the co-occurring interferer is preserved at its original azimuth. 
In contrast, the baseline methods suffer from incomplete trajectories, spatial jitter, or spurious displacement of the non-target sound. These results demonstrate our model's capability to precisely manipulate the designated source while strictly preserving temporal locality and non-target spatial integrity.
The divergence in LSD and FAD stems fundamentally from differing processing paradigms. Separation pipelines rely on time-frequency masking to directly reuse pristine spectral details, trivially yielding lower acoustic distances even when failing in trajectory control or background stability. In contrast, our generative approach reconstructs the entire scene via a VAE decoder, targeting flexible spatial editability rather than direct spectral retention.

\subsection{Source Removal Task}
\label{sec:res_removal}
Table~\ref{tab:removal} shows that our method achieves the best performance across all metrics on the Removal Benchmark. The lowest IV and DOA$^{\ast}$ demonstrate that the residual soundfield maintains accurate spatial energy distribution and directional structure after target removal. Concurrently, the lowest DSE and LSD indicate that our model achieves the intended directional energy suppression while minimizing spectral distortion on the non-target components, which is further supported by the lowest FAD.
The Same-Class Removal Challenge eliminates category label semantic shortcuts, requiring the model to perform spatial instance selection based solely on coarse directional instructions, such as ``left'' or ``right'', to distinguish between sources of the same acoustic class. Under this strict setup, our method consistently outperforms all baselines across all metrics. Crucially, the simultaneous reduction in DSE and residual DOA$^{\ast}$
confirms dual spatial precision: our model accurately suppresses energy at the target location while preserving the physical position of the intra-class interferer. 
The latent-space visualization in 
As Fig.~\ref{fig:cases}(b) shows, when editing between two same-class sources, our method eliminates the energy peak at the target direction while maintaining the interferer at its original azimuth. In contrast, the baseline exhibits severe spatial confusion by erroneously suppressing the interferer while leaving the target source. 
Fig.~\ref{fig:vae_alignment} further shows that NativeFOA-VAE latents align with prompt direction categories, supporting spatial disambiguation of same-class sources.

\subsection{Source Replacement Task}
\label{sec:res_replace}
Replace requires target localization and insertion of a new source with consistent spatial and room-acoustic attributes. Table~\ref{tab:replace} shows that our method achieves the best results across all spatial accuracy, acoustic matching, and audio quality metrics. Lower localization errors indicate more accurate source placement, while lower F-GRAM indicates greater similarity to the reference in both acoustic and spatial representations. The reduction in FAD further supports the distributional audio quality of the edited scene.
Our method jointly performs localization and acoustic integration in the native FOA domain. The OmniSep and MARS-Sep instead use two-stage separation-and-rendering pipelines. They first remove the target and estimate its direction using an external SELD model, then render the replacement using that estimate and the ground-truth room impulse response from data synthesis. Despite this additional supervision, localization errors, target leakage, and non-target distortion can propagate through the cascade and remain in the final mixture. Our method achieves lower spatial and acoustic errors while preserving the residual scene, as illustrated in Fig.~\ref{fig:cases}(c): the non-target source remains near its original direction, whereas the baselines introduce larger directional shifts. Our method yields slightly lower spectral fidelity under LSD than the separation-based methods because VAE decoding reconstructs the full scene, whereas time–frequency masking retains observed spectral detail.

\begingroup
\setlength{\tabcolsep}{4pt}
\begin{table}\centering\caption{Source replacement results on NativeFOA-Bench. IV and DOA$^\ast$ assess spatial accuracy; F-GRAM measures acoustic and spatial consistency; LSD and FAD assess audio fidelity.
Lower is better for all metrics.}\label{tab:replace}
\begin{tabular}{lccccc}
\toprule
Method  & F-GRAM $\downarrow$  & IV($^\circ$)$\downarrow$ & DOA$^{\ast}$($^\circ$)$\downarrow$ & FAD$\downarrow$ & LSD$\downarrow$\\
\midrule
SwanWeave~\cite{SwanWeave}  & 0.37 & 69.76 & 79.44 & 0.43 &2.19\\
MARS-Sep~\cite{zhang2025marssepmultimodalalignedreinforcedsound} 
 & 0.28 & 52.24 & 47.42 & 0.21 &1.29\\
OmniSep~\cite{cheng2025omnisep} 
 & 0.22 & 48.91 & 46.02 & 0.17 &\textbf{1.02}\\
\textbf{Ours}  & \textbf{0.19} & \textbf{44.07} & \textbf{26.59} & \textbf{0.15} & 1.54 \\
\bottomrule
\end{tabular}
\end{table}
\endgroup

\section{Conclusion}
We presented NativeFOA, a unified framework for spatial audio representation, instruction-guided editing, and evaluation in the native FOA domain. 
NativeFOA-VAE learns spatially consistent FOA representations through scalable data construction and spatial reconstruction objectives, while the conditional flow-matching editor supports source trajectory modification, removal, and replacement with frame-aligned audio conditioning.
The model provides temporally localized trajectory control, selectively removes spatially specified targets even under same-class ambiguity, and transfers the target's spatial and acoustic
attributes to newly introduced content. 
By unifying representation, editing, and evaluation in the native sound-field domain, NativeFOA establishes a foundation for flexible and spatially coherent immersive audio creation.


\section{ACKNOWLEDGMENT}
AI tools were used for language polishing and did not contribute to the technical content of this work.
\section{COMPLIANCE WITH ETHICAL STANDARDS}
This study did not require ethical approval under our institutional guidelines.

\bibliographystyle{IEEEtran}
\bibliography{refs}

\end{document}